\documentclass[aps,prl,twocolumn,longbibliography,superscriptaddress,nobalancelastpage,floatfix]{revtex4-2}
\usepackage[T1]{fontenc}
\usepackage{xcolor}
\definecolor{prllinkblue}{RGB}{46,48,146}

\usepackage{amsmath,amssymb,amsthm,bm,graphicx,times,tikz}
\usepackage[colorlinks=true,citecolor=prllinkblue,linkcolor=prllinkblue,
urlcolor=prllinkblue,filecolor=prllinkblue,pdfborder={0 0 0}]{hyperref}
\renewcommand{\eqref}[1]{\hyperref[#1]{\textup{(\ref*{#1})}}}

\makeatletter
\AtBeginDocument{%
 \renewcommand{\NAT@open}{\textcolor{prllinkblue}{[}}%
 \renewcommand{\NAT@close}{\textcolor{prllinkblue}{]}}%
 \renewcommand{\NAT@sep}{\textcolor{prllinkblue}{,}}%
}
\makeatother

\newtheorem{theorem}{Theorem}
\newcommand{\I}{\mathbb I}
\newcommand{\Tr}{\operatorname{Tr}}
\newcommand{\ket}[1]{\lvert#1\rangle}
\newcommand{\bra}[1]{\langle#1\rvert}
\newcommand{\proj}[1]{\ket{#1}\bra{#1}}
\newcommand{\Diss}[1]{\mathcal D[#1]}

\newcommand{\norm}[1]{\lVert#1\rVert}
\newcommand{\SM}{SM}

\ExplSyntaxOn
\AtBeginDocument{
  \NewCommandCopy\QJLoriginalcite\cite
  \RenewDocumentCommand\cite{m}{
    \tl_set:Nn \l_tmpa_tl {#1}
    \tl_remove_all:Nn \l_tmpa_tl {~}
    \tl_replace_all:Nnn \l_tmpa_tl {SupervisedLearningwithQuantumHamiltonianEmbeddings}{Molteni2026SupervisedLearningWith}
    \exp_args:NV \QJLoriginalcite \l_tmpa_tl
  }
}
\ExplSyntaxOff
\hypersetup{pdftitle={Quantum Machine Learning through Quantum Jumps with Provable Guarantees}}
\begin{document}
\title{Quantum Machine Learning through Quantum Jumps with Provable Guarantees}

\author{Muchun Yang}
\thanks{These authors contributed equally to this work.}
\affiliation{Department of Physics, Tsinghua University, Beijing 100084, China}

\author{Xi Huang}
\thanks{These authors contributed equally to this work.}
\affiliation{Department of Mechanical Engineering, Santa Clara University, Santa Clara, California 95053, USA}

\author{Di Luo}
\thanks{diluo@tsinghua.edu.cn}
\affiliation{Department of Physics, Tsinghua University, Beijing 100084, China}
\affiliation{C.N. Yang Institute of Advanced Study, Tsinghua University, Beijing 100084, China}

\begin{abstract}
Machine learning has attracted considerable interest as a potential application of quantum computing. However, training variational quantum models remains challenging and often computationally expensive. Here, we introduce quantum jump learning (QJL), a gradient-free framework for quantum machine learning with provable guarantees. For a fixed data encoding, QJL iteratively updates the quantum state through a local trace-preserving channel without requiring circuit optimization or postselection. We prove exponential convergence of the averaged dynamics, relate the prediction risk of the stationary state to the spectrum of the data Hamiltonian, and derive a uniform generalization bound. We further introduce a gradient-free search that adjusts the encoding schemes by comparing predictions across separate QJL runs without differentiating through the quantum evolution. Numerical simulations and experiments on a superconducting quantum processor demonstrate competitive performance on MNIST, Fashion-MNIST, and CIFAR-10 classification tasks. QJL combines rigorous theoretical guarantees with efficient experimental implementation, opening a path toward efficient, gradient-free quantum machine learning. 
\end{abstract}
\maketitle

\begingroup
\textit{Introduction.---}
Quantum machine learning explores how quantum resources can improve
the representation and processing of data~\cite{Biamonte2017QuantumMachineLearning,Huang2021PowerOfData,Liu2021ARigorousAnd}.
Accurate prediction with feasible training and measurement costs is a
central challenge. A widely studied approach uses parametrized quantum circuits,
whose gate parameters are optimized classically to minimize a loss
function~\cite{Cerezo2021VariationalQuantumAlgorithms,Benedetti2019ParameterizedQuantumCircuits}.
Circuit learning, circuit-centric classifiers, and deep quantum neural networks
provide examples of this approach~\cite{Mitarai2018QuantumCircuitLearning,Schuld2020CircuitCentricQuantum,Beer2020TrainingDeepQuantum}. However, training these circuits can require substantial resources. Gradients
can become exponentially small with system size, producing barren
plateaus~\cite{McClean2018BarrenPlateausIn,Larocca2025BarrenPlateausIn,Cerezo2025DoesProvableAbsence}
whose severity depends on the cost function and circuit
expressibility~\cite{Cerezo2021CostFunctionDependent,Holmes2022ConnectingAnsatzExpressibility}.
Noise can further suppress gradients as circuit depth
increases~\cite{Wang2021NoiseInducedBarren}.
Parameter-shift training also requires repeated circuit executions,
with measurement costs growing with the number of parameters and
the required precision~\cite{Schuld2019EvaluatingAnalyticGradients}.
Moreover, parameter optimization can be intractable in the worst
case~\cite{Bittel2021TrainingVariationalQuantum}.
These difficulties motivate direct updates of the quantum model
without a variational circuit-parameter search.

Quantum learning does not necessarily require optimizing circuit
parameters. Quantum linear-algebra methods~\cite{Wiebe2012QuantumAlgorithmFor,Rebentrost2014QuantumSupportVector}
solve regression and classification problems using quantum algorithms
for linear systems. Another strategy is to process data with a fixed
quantum device and train a classical model using the measurement
results. This strategy is adopted in quantum kernel methods~\cite{Schuld2019QuantumMachineLearning,Havlicek2019SupervisedLearningWith,Liu2021ARigorousAnd}
and quantum reservoir computing and extreme learning~\cite{Fujii2017HarnessingDisorderedEnsemble,Innocenti2023PotentialAndLimitations}. Another important approach uses quantum state
preparation or evolution driven by the training data~\cite{Ye2025QuantumAutomatedLearning,Molteni2026SupervisedLearningWith,Acedo2026QuantumHamiltonianEvolution}.
The resulting quantum state is used to make predictions on new inputs.
Spectral properties of the data-dependent operators can then be used
to analyze convergence and bound prediction errors~\cite{Ye2025QuantumAutomatedLearning,Molteni2026SupervisedLearningWith}.
Despite these advances, a key open question is how to develop quantum learning protocols that provide rigorous guarantees on convergence and generalization while remaining experimentally feasible on near-term quantum devices.

In this work, we introduce quantum jump learning (QJL) by encoding
the training data into the dynamics of an open quantum system.  
Recently, dissipative dynamics provided a physical route to quantum state
preparation through engineered interactions with an
environment~\cite{Lin2025DissipativePreparationOf,Poyatos1996QuantumReservoirEngineering,Kraus2008PreparationOfEntangled,Verstraete2009QuantumComputationAnd,Barreiro2011AnOpenSystem,Schindler2013QuantumSimulationOf,Shankar2013AutonomouslyStabilizedEntanglement, Ding2024SingleAncillaGround,Zhan2026RapidQuantumGround,Ding2026SimpleAndEfficient,Sannia2024EngineeredDissipationTo}.
Inspired by such progress, quantum jump learning allows each training example to specify an update of
the model state, so that repeated dissipative evolution carries out
the training without variational circuit optimization, postselection, or amplitude amplification.
This gives a physical description of learning in which the convergence
of training and the quality of predictions can be studied together.
We relate the prediction risk of the stationary state to the spectral
properties of the encoded data and establish bounds on generalization
to unseen inputs for an independently fixed encoding. We further develop a gradient-free encoding search which uses the predictions of the trained state to update the encoding between runs. We numerically verify this procedure on MNIST, Fashion-MNIST and CIFAR-10 classification tasks and implement QJL on a superconducting processor with high performance. Our results establish quantum jump learning as a gradient-free approach to quantum machine learning that combines rigorous theoretical guarantees with experimental efficiency.
\endgroup

\begin{figure*}[t]
\centering
\includegraphics[width=\textwidth]{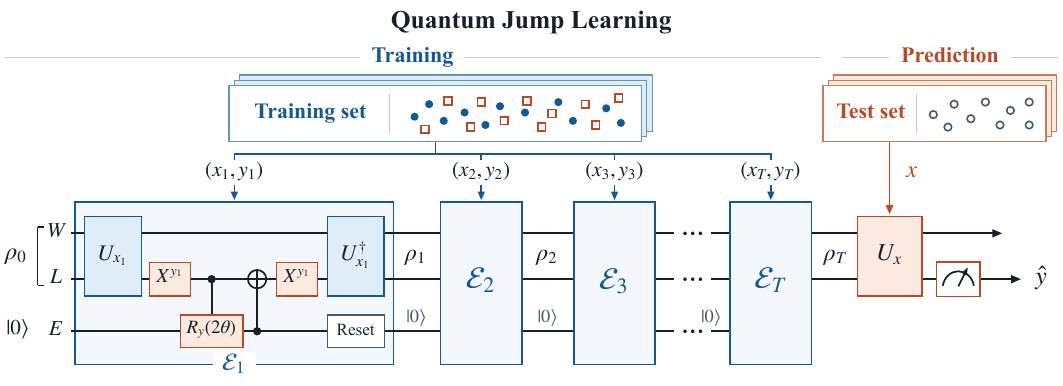}
\caption{Quantum jump learning and prediction. At step $t$, the training example $(x_t,y_t)$ determines the channel $\mathcal E_t$ that updates the model state. The first step shows the full binary circuit. Later steps repeat it with new examples. We reset the environment $E$ between steps. For a test input $x$, we apply $U_x$ to fresh copies of $\rho_T$ and measure the label register $L$ to predict $\hat y$.}
\label{fig:step}
\end{figure*}

\textit{Learning framework.---}
We consider supervised classification with a training set
$S=\{(x_i,y_i)\}_{i=1}^{m}$.
Here $\mathcal D$ is a probability distribution on labeled examples
$(x,y)\in\mathcal X\times\mathcal Y$, where $\mathcal X$ is the input
space and $\mathcal Y$ contains $k$ class labels. The $m$ examples are
drawn independently from $\mathcal D$, denoted $S\sim\mathcal D^{\otimes m}$.
We first fix the data-encoding map $x\mapsto U_x$. Such maps specify the
quantum representation of the inputs~\cite{Schuld2019QuantumMachineLearning,Havlicek2019SupervisedLearningWith}. The learning system
comprises a work register $W$ and a label register $L$.
Each data sample $x$ specifies a unitary $U_x$ on $W\otimes L$, and a density operator $\rho$ represents the learned model. Prediction consists of applying $U_x$ and
measuring $L$, with orthogonal label projectors
$\Pi_y=\I_W\otimes\proj{y}_L$. 
For each training example, we introduce the projectors
$P_i=U_{x_i}^{\dagger}\Pi_{y_i}U_{x_i}$ and $Q_i=\I-P_i$,
corresponding to correct and incorrect predictions, respectively.
These projectors play a dual role in characterizing the prediction
risk and constructing the learning dynamics.
The data Hamiltonian~\cite{Ye2025QuantumAutomatedLearning} is
$H_S=\frac{1}{m}\sum_i Q_i$.
The empirical risk $R_S(\rho)=\Tr(H_S\rho)$ is the mean probability of an
incorrect outcome in a label measurement. Its minimum over all states is
$E_g(S)=\lambda_{\min}(H_S)$. Training therefore prepares the model state through a sequence of data-dependent updates, without variational circuit optimization. Each training example determines an operation that acts on the state produced by the preceding step. The learned model may be pure or mixed, with prediction probabilities that depend linearly on $\rho$. Mixed-state models have also been studied in parametrized quantum learning~\cite{Coyle2025TrainingEfficientDensity}. After $T$ training steps, we predict the label of an unseen input $x$ by preparing the learned state $\rho_T$, applying $U_x$, and measuring $L$. This is equivalent to measuring the POVM $\{U_x^\dagger\Pi_yU_x\}_{y\in\mathcal Y}$ on $\rho_T$ (Further details are given in the Supplemental Material (SM)~\cite{SM}, Sec.~S1).

\textit{Quantum jump learning.---}
For each training example $(x_i,y_i)$, we construct a completely
positive and trace-preserving (CPTP) learning channel
\begin{equation}
 \mathcal E_i(\rho)=M_{0i}\rho M_{0i}^{\dagger}
                  +\gamma\sum_\mu J_{i\mu}\rho J_{i\mu}^{\dagger},
 \label{eq:local}
\end{equation}
where $0<a<1$ and $\gamma=1-a^2$. The index $\mu$ labels the jump channels, whose operators satisfy $J_{i\mu}P_i=0,\qquad P_iJ_{i\mu}=J_{i\mu},\qquad
 \sum_\mu J_{i\mu}^{\dagger}J_{i\mu}=Q_i$. The no-jump operator is $M_{0i}=P_i+aQ_i=\I-(1-a)Q_i$.
Since $M_{0i}^{\dagger}M_{0i}=P_i+a^2Q_i$, Kraus completeness follows: $M_{0i}^{\dagger}M_{0i} +\gamma\sum_\mu J_{i\mu}^{\dagger}J_{i\mu} =P_i+(a^2+\gamma)Q_i=\I$.
For binary classification problems, a single jump operator is
$J_i=U_{x_i}^\dagger(\I_W\otimes\ket{y_i}\bra{1-y_i})U_{x_i}$. For $k$ classification problems, we choose
$J_{ij}=U_{x_i}^\dagger(\I_W\otimes\ket{y_i}\bra j)U_{x_i}$
for each $j\ne y_i$. Figure~\ref{fig:step} illustrates the process of quantum jump learning.
Further details are given in the \SM~\cite{SM}, Sec.~S1. 

For a fixed training set $S$ and starting from $\rho_0$, each step independently selects an index
$I_t$ uniformly from $\{1,\ldots,m\}$ and applies $\mathcal E_{I_t}$.
After $T$ steps and averaged over the
sampled indices and environmental outcomes, the final state is
$\rho_T=\overline{\mathcal E}_S^{\,T}(\rho_0)$, where
$\overline{\mathcal E}_S=\frac{1}{m}\sum_i\mathcal E_i$.
Setting $a=e^{-\kappa\Delta t/2}$, with dissipation rate $\kappa>0$
and time step $\Delta t$, gives the continuous-time limit
\begin{equation}
 \dot\rho=\frac{\kappa}{m}\sum_{i\mu}\Diss{J_{i\mu}}(\rho)  
=
-\frac{\kappa}{2}\{H_S,\rho\}
+
\frac{\kappa}{m}\sum_{i,\mu}
J_{i\mu}\rho J_{i\mu}^\dagger
 \label{eq:localL}
\end{equation}
as $\Delta t\to0$. Here
$\Diss{J}(\rho)=J\rho J^\dagger-\{J^\dagger J,\rho\}/2$
is the Lindblad dissipator~\cite{Lindblad1976OnTheGenerators,Gorini1976CompletelyPositiveDynamical},
and $\{A,B\}=AB+BA$ denotes the anticommutator. Here, QJL naturally recasts machine learning as a process of dissipative quantum dynamics. Eq.~\eqref{eq:localL} will drive the model state to the low energy subspace of $H_S$.

\textit{Theoretical guarantees.---}
Convergence to a target subspace depends on the structure of the dissipative dynamics~\cite{Ticozzi2009AnalysisAndSynthesis}. We derive convergence and risk bounds when each target projector $P_i=\proj{g_i}$ has rank one for the channel in Eq.~\eqref{eq:local}. 
Choose the reset channel $\mathcal E_i(\rho)=M_{0i}\rho M_{0i}+\gamma\Tr(Q_i\rho)P_i$. For $d=\dim(\mathcal H_W\otimes\mathcal H_L)$, write
$P_S=\I-H_S=\sum_{j=1}^{d}p_j\proj{j}$ with $p_1\geq\cdots\geq p_d\geq0$ and $\sum_jp_j=1$, where $\ket j$ are orthonormal eigenvectors of $P_S$.
Let $\rho_*$ be the fixed point of channel $\overline{\mathcal E}_S$ and satisfy $\overline{\mathcal E}_S(\rho_*)=\rho_*$. Note that $\rho_*$ is generally different from the ground state of $H_S$. 

\begin{theorem}[]
\label{thm:local}
The averaged channel $\overline{\mathcal E}_S$ associated with
Eq.~\eqref{eq:local} has a unique fixed point $\rho_*$, which obeys
the stationary equation
$(1+a)\rho_*=a\{P_S,\rho_*\}+(1+a)P_S-2a\mathcal P_S(\rho_*)$,
where $\mathcal P_S(\rho)=\frac{1}{m}\sum_iP_i\rho P_i$.
Starting from $\rho_0$, the averaged state after $T$ steps satisfies
\begin{align}
 \norm{\rho_T-\rho_*}_2
 \leq a^T\norm{\rho_0-\rho_*}_2.
\end{align}
For $1\leq r<d$, let
$\tau_r=\sum_{j>r}p_j$. 
The stationary excess risk is bounded by
\begin{align}
 R_S(\rho_*)-E_g(S)
 \leq\min_r \bigg[(p_1-p_r)+\frac{p_r(1+a)\tau_r}{1+a-2ap_{r+1}}\bigg].
\end{align}
\end{theorem}
Theorem~\ref{thm:local} is proved in the \SM~\cite{SM}, Secs.~S2 and S3. From Theorem~\ref{thm:local}, smaller $a$ gives stronger contraction per update, while the number of steps sufficient to reach a Hilbert--Schmidt error $\epsilon$ grows logarithmically with $1/\epsilon$. 
The spectral bound instead controls the predictive performance of the stationary state.
A narrow leading spectral band of $P_S=I-H_S$, corresponding to a narrow low-energy band of the data Hamiltonian $H_S$, gives a small stationary excess-risk bound when the tail weight $\tau_r$ is small. Choosing $r=1$ gives $R_S(\rho_*)-E_g(S)\leq p_1(1+a)(1-p_1)/(1+a-2ap_2)$, whose right-hand side approaches $p_1(1-p_1)/(1-p_2)$ as $a\to1^-$.
Further discussion, including the construction for higher-rank $P_i$ and the properties of mixed stationary state, is given in the \SM~\cite{SM}, Secs.~S1, S3, and S5. 

We treat statistical error separately from dynamical error. Generalization
has been analyzed through circuit complexity, quantum information, and
learning-theoretic approaches~\cite{Caro2022GeneralizationInQuantum,Banchi2021GeneralizationInQuantum,GilFuster2024UnderstandingQuantumMachine}.
The population risk is $R_{\mathcal D}(\rho):=\mathbb{E}_{(x,y)\sim\mathcal D} \bigl[1-\Tr(\Pi_y U_x\rho U_x^\dagger)\bigr]$, and $E_g(\mathcal D):=\min_\rho R_{\mathcal D}(\rho)$ is its optimum.
\begin{theorem}
\label{thm:generalization}
For an encoding map fixed independently of $S$ and any $0<\delta<1$,
with probability at least $1-\delta$ over the i.i.d. draw
$S\sim\mathcal D^{\otimes m}$,
\begin{equation}
 \sup_\rho|R_{\mathcal D}(\rho)-R_S(\rho)|
 \leq\varepsilon_{\rm gen}
 :=\sqrt{\frac{4\ln(2d/\delta)}m}.
 \label{eq:generalization}
\end{equation}
\end{theorem}
Theorem~\ref{thm:generalization} is proved in the \SM~\cite{SM}, Sec.~S4.
For the learning dynamics considered in Theorem~\ref{thm:local}, the population excess risk $R_{\mathcal D}(\rho_T)-E_g(\mathcal D)$ after $T$ steps is bounded by the stationary empirical excess risk in that theorem, plus $\tfrac12\norm{\rho_T-\rho_*}_1+2\varepsilon_{\rm gen}$. Further details on the combined bound and preprocessing assumptions are given in the \SM~\cite{SM}, Secs.~S4 and S6. 

The above two theorems imply that QJL can achieve rapid training even for small spectral gap. The engineered dissipation guarantees exponential relaxation independently of the spectral gap of the data Hamiltonian, while the stationary excess risk is bounded by its low-energy spectral structure. Generalization follows from the concentration of the empirical data Hamiltonian around its population counterpart.

\textit{Quantum-circuit implementation.---}
Digital quantum circuits can simulate dissipative evolution~\cite{Kliesch2011DissipativeQuantumChurch,Cleve2017LindbladEvolution}. Fig.~\ref{fig:step} illustrates the training and prediction procedures. Each training step consists of encoding with $U_x$, a dissipative interaction, and decoding with $U_x^\dagger$. The encoding and decoding act on both $W$ and $L$, while the dissipative interaction couples only $L$ to the environment. The same dissipative circuit can therefore be reused for all examples and only the encoding gates and label flips need to change. For a binary training example $(x,y)=(x_i,y_i)$ with $y\in\{0,1\}$, we first apply $X_L^y$ to map the correct label $\ket y_L$ to $\ket0_L$. Here $X_L^y$ is the identity for $y=0$ and a Pauli-$X$ gate on $L$ for $y=1$, so that $X_L^y\ket y_L=\ket0_L$. An environment qubit $E$, initialized in $\ket0_E$, implements a system environment dilation~\cite{Stinespring1955PositiveFunctionsOn} with isometry
\begin{equation}
 \begin{split}
 G\ket{0_L0_E}&=\ket{0_L0_E},\\
 G\ket{1_L0_E}&=a\ket{1_L0_E}+\sqrt\gamma\ket{0_L1_E}.
 \end{split}
 \label{eq:binary}
\end{equation}
A complete update applies $U_x$, $X_L^y$, $G$, $X_L^y$, and $U_x^\dagger$ in this order, followed by tracing out $E$~\cite{Ciccarello2022QuantumCollisionModels}. For $\theta=\arccos a$, the isometry $G$ is realized by a label-controlled rotation $R_{\mathrm y}(2\theta)$ on $E$, followed by $\operatorname{CNOT}_{E\to L}$. Here $R_{\mathrm y}(\varphi)=e^{-i\varphi Y/2}$, with $Y$ the Pauli-$Y$ operator. The induced channel has Kraus operators $M_0=P_i+aQ_i$ and $M_1=\sqrt\gamma\,U_x^\dagger(\I_W\otimes\ket y\bra{1-y})U_x$. Decomposing the controlled rotation gives a dissipative block with three CNOTs and two single-qubit rotations, in addition to the label flips~\cite{Shende2006SynthesisOfQuantum}. This cost is independent of the size of $W$. Ancilla-based decompositions are also available for general single-qubit channels~\cite{Wang2013SolovayKitaevDecomposition}. This circuit exactly implements the quantum jump learning channel $\mathcal E_i$ defined in Eq.~\eqref{eq:local}. 

For $k$ classes, we apply the binary dissipative step independently to each label qubit. For $q=\lceil\log_2 k\rceil$ label qubits, each qubit couples to its own environment qubit through Eq.~\eqref{eq:binary}, and all $q$ interactions can run in parallel. Writing the correct label in binary as $y=y_1\cdots y_q$, we relabel it as the all-zero string using $X_L^y=\bigotimes_{\ell=1}^qX_{L_\ell}^{y_\ell}$. In this relabeled basis, the no-jump operator is $k_0^{\otimes q}$, where $k_0=\proj0+a\proj1$. A bit string $z$ therefore acquires the amplitude factor $a^{\mathrm{wt}(z)}$, where $\mathrm{wt}(z)=\sum_{\ell=1}^qz_\ell$ counts its nonzero bits. The dissipative block requires $O(q)$ elementary gates and has constant depth when the label--environment pairs are operated in parallel. Further circuit details are given in the \SM~\cite{SM}, Sec.~S5.

\begin{figure}[t]
\centering
\includegraphics[width=\columnwidth]{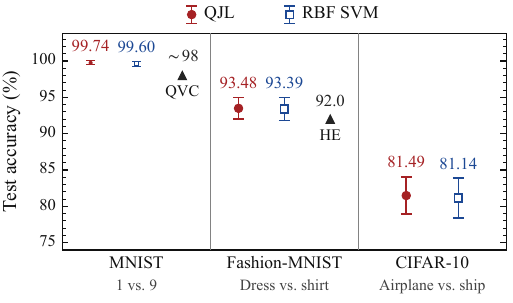}
\caption{Mean test accuracy of QJL and radial basis function support vector machines (RBF SVMs)~\cite{Support-vectornetworks} using the same features and data splits. Horizontal error bars show one sample standard deviation across 40 splits. Triangles show published accuracies under different protocols for a quantum variational classifier (QVC)~\cite{QuantumAdversarialMachineLearning} and Hamiltonian embedding (HE)~\cite{Molteni2026SupervisedLearningWith}.}
\label{fig:comparison}
\end{figure}

\textit{Gradient-free encoding search.---}
In practice, the encoder $U(x;\lambda)$ depends on an encoding scheme $\lambda$, determining which observable we measure on the learned state~\cite{PerezSalinas2020DataReUploading,Schuld2021EffectOfData}. We fix $\lambda$ during each QJL run and use the predictions to choose the next trial. We use a rank-based variant of natural evolution strategies (NES) with paired perturbations~\cite{EvolutionStrategiesasaScalableAlternativetoReinforcementLearning} to search $\lambda$ including both encoder parameters and circuit topology. We score an encoder using the probability it assigns to the correct label of each training image. The score favors improvements on images with small or negative classification margins. In each round we construct eight directions in the space of rotation weights and biase. 
We form search directions by subtracting the weighted sum of training features for one class from that for the other. Images with small or negative margins receive greater weight. We also rescale individual rotations and reuse successful updates from earlier rounds.
We draw eight Gaussian coefficient vectors $\epsilon_b$ to form random combinations of these directions. For each combination, we evaluate both signs and rank the resulting 16 training scores $F_b^\pm$ together. With $u_b^\pm$ denoting the centered ranks, the search direction is $g=\sum_b (u_b^+-u_b^-)\epsilon_b$. We test two step sizes along $g$ and retain the highest-scoring encoder among the current encoder, the 16 probes, and the two proposals. See the \SM~\cite{SM}, Secs.~S6--S7. We note that such search is gradient free and does not require derivatives of the quantum dynamics.

\medskip
\textit{Numerical results.---}
Fig.~\ref{fig:comparison} compares the selected QJL encoders with matched RBF SVMs with default hyperparameters on three tasks, each with 448 training, 112 validation, and 240 test images per split. For MNIST~\cite{Gradient-BasedLearningAppliedtoDocumentRecognition}, all ten qubits start in \(\ket{0}\). For Fashion-MNIST and CIFAR-10, the label starts in \(\ket{+}\) and the nine work qubits in \(\ket{0}\). MNIST and Fashion-MNIST use a single layer of ten parallel \(R_x\) rotations followed by a nearest-neighbor CNOT sweep toward the label. CIFAR-10~\cite{LearningMultipleLayersofFeaturesfromTinyImages} uses two such layers. Between them we rotate the label about \(z\) and undo the first sweep.

For MNIST, we correct the slant of each digit and combine 28 pooled pixel values, 12 enclosed-area features, and 324 histogram of oriented gradients (HOG) features. For Fashion-MNIST, we combine 49 pooled pixel features with 324 HOG features. For CIFAR, we augment 32 principal components with their 528 distinct quadratic products. 
We score each candidate on all 448 training images. For CIFAR-10 we reshuffle class-balanced pairs each search round. For each split, we use validation data to select one checkpoint per random start and average the test accuracies of all nine starts. The selected models undergo 128, 256, and 448 dissipative updates, respectively.

In Fig.~\ref{fig:comparison}, the mean test accuracies of QJL and the matched RBF SVM are \(99.74\%\) and \(99.60\%\) for digits 1 and 9, \(93.48\%\) and \(93.39\%\) for dress versus shirt, and \(81.49\%\) and \(81.14\%\) for airplane versus ship, respectively. The mean differences favor QJL by 0.13, 0.10, and 0.35 percentage points, respectively, and are small compared with the variation across splits. For context, Lu, Duan, and Deng reported approximately \(98\%\) on unperturbed digits~\cite{QuantumAdversarialMachineLearning}, and Molteni \emph{et al.} reported \(92.0\%\) for dress versus shirt over five selected hardware runs~\cite{Molteni2026SupervisedLearningWith}. See the \SM~\cite{SM}, Sec.~S7.

\begin{figure}[t]
\centering
\includegraphics[width=\columnwidth]{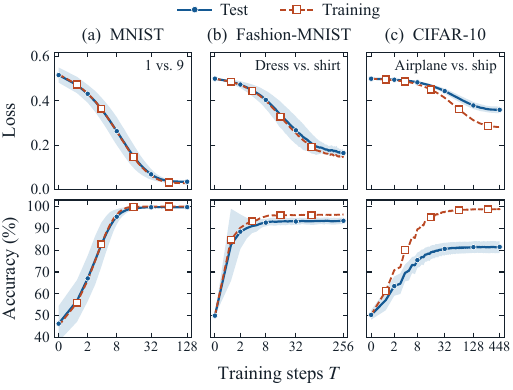}
\caption{Quantum jump learning with fixed, previously selected encoders. Columns show (a)~MNIST, (b)~Fashion-MNIST, and (c)~CIFAR-10. The top row shows the loss (mean probability of an incorrect outcome). The bottom row shows classification accuracy. Blue circles and orange squares mark selected steps on the test and training curves, respectively. We average nine runs per split and then average over 40 splits. Shading shows one sample standard deviation across splits for the test curves. The horizontal axes are logarithmic in $1+T$ and end at 128, 256, and 448 training steps, respectively.}
\label{fig:curves}
\end{figure}

Fig.~\ref{fig:curves} shows the training dynamics when we replay each selected encoder from its initial state. At $T=0$ the encoder has already been optimized, but the model state has not yet undergone a dissipative update. For MNIST, the mean test accuracy rises from $46.34\%$ at $T=0$ to $99.08\%$ after 16 updates and $99.74\%$ after 128 updates. Over the same 128 updates, the mean test risk decreases from $0.5164$ to $0.0354$. For Fashion-MNIST and CIFAR-10 the largest gains in accuracy occur in the first few updates.

\begin{figure}[t]
\centering
\includegraphics[width=\columnwidth]{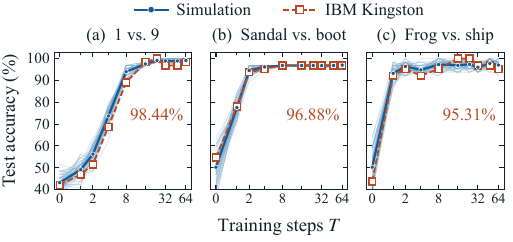}
\caption{Test accuracy on IBM Kingston for (a)~MNIST digits 1 versus 9, (b)~Fashion-MNIST sandal versus ankle boot, and (c)~CIFAR-10 frog versus ship. Orange squares show one hardware run per task. Percentages give the hardware accuracies at $T=64$. Thin blue curves show 64 repetitions of shot sampling under a fixed noise model, and the dark blue curve shows their mean. The horizontal axes are logarithmic in $1+T$.}
\label{fig:fixed}
\end{figure}

\medskip
\textit{Experimental results.---}
An important feature of QJL is that it requires neither postselection nor amplitude amplification, providing a simple and efficient experimental realization on near-term quantum hardware.
We implemented QJL on IBM Kingston using ten system qubits and one resettable environment qubit. The results are shown in Fig.~\ref{fig:fixed}. For each task, we optimized the encoder offline on 128 training images and held it fixed on the processor. At each checkpoint, we applied the first $T$ updates and classified the same 64 test images using 128 shots per image. After 64 steps, QJL correctly classified 63 of 64 images ($98.44\%$) for digits 1 versus 9, 62 ($96.88\%$) for sandal versus ankle boot~\cite{Xiao2017FashionMNISTA}, and 61 ($95.31\%$) for frog versus ship. See the \SM~\cite{SM}, Sec.~S8.

\medskip
\begingroup
\textit{Discussion and outlook.---}
We have introduced quantum jump learning based on data-dependent dissipative dynamics, without variational circuit optimization. We establish convergence and prediction guarantees, incorporate gradient-free encoding search into the learning process, and demonstrate the framework through numerical simulations and quantum hardware experiments. Our work brings together gradient-free training, rigorous learning guarantees, and efficient experimental implementation within a unified quantum learning framework. More broadly, our results suggest a new avenue for developing quantum learning algorithms through the engineering of open system dynamics.

One open question for future investigation is how to design encodings and dissipative updates that jointly improve prediction accuracy and reduce the bias of the stationary state. Extending the stationary-risk bounds to higher-dimensional target subspaces would cover a broader range of models with work registers and multiclass readout. 
Another related question is which properties of the encoding and dissipative dynamics could yield a quantum advantage, and how these properties could guide the design of more effective encoding circuits. A promising direction is to extend QJL beyond supervised learning and explore the use of shadow-based methods and classical surrogates to reduce prediction costs~\cite{Aaronson2018ShadowTomographyOf,Huang2020PredictingManyProperties,Jerbi2024ShadowsOfQuantum,Schreiber2023ClassicalSurrogatesFor}. Developing a unified theory of how data-access and readout errors affect predictive performance could pave the way for scalable QJL protocols with provable trade-offs between accuracy and resource efficiency.

\endgroup

\medskip
\begingroup
\textit{Acknowledgments.---} DL acknowledges support from the Beijing Major Science and Technology Project under Contract No. Z251100008125036.

\endgroup

\nocite{Choi1975CompletelyPositiveLinear,Tropp2012UserFriendlyTail,ProximalPolicyOptimizationAlgorithms,Adam:AMethodforStochasticOptimization,HighDimensionsandHeavyTailsforNaturalEvolutionStrategies,ASimpleModificationinCMA-ESAchievingLinearTimeandSpaceComplexity,LargeScaleBlack-BoxOptimizationbyLimited-MemoryMatrixAdaptation,SMAC3:AVersatileBayesianOptimizationPackageforHyperparameterOptimization,Algorithm1027:NOMADVersion4:NonlinearOptimizationwiththeMADSAlgorithm}
\bibliography{bib}
\end{document}